\documentclass[pre, twocolumn, showpacs, preprintnumbers]{revtex4}

\usepackage{amssymb}
\usepackage{graphicx}
\usepackage{amsmath}
\usepackage{bm}
\usepackage{latexsym}
\usepackage{times}
\DeclareMathAlphabet{\mathpzc}{OT1}{pzc}{m}{it}
\DeclareMathAlphabet{\mathcalligra}{T1}{calligra}{m}{n}
\usepackage{setspace}

\usepackage{placeins}

\begin{document}
\preprint{APS/123-QED}

\title{Significance of the time-convolutionless mode-coupling theory II\\-- Numerical verification based on the Percus-Yevick static structure factor for hard spheres}
\author{Michio Tokuyama}
\address{Professor Emeritus, Institute of Fluid Science, Tohoku University, Sendai 980-8577, Japan}

\date{\today}
\begin{abstract}
This paper demonstrates how to numerically solve the recursion equation recently derived from the time-convolutionless mode-coupling theory (TMCT) to capture the dynamics of glass-forming liquids. The numerical calculations are simply performed based on the Percus-Yevick static structure factor for hard spheres. First, we solve the equation for the non-ergodicity parameter $f_c(q)$ at different values of the wavenumber cutoff $q_c$. Then, the critical volume fraction $\phi_c$ is obtained at each value of $q_c$. Second, we solve the TMCT recursion equation self-consistently under the condition that the calculated long-time self-diffusion coefficient coincides with that obtained by the simulation results. The wavenumber cutoff $q_c$ is then found at different values of $\phi$. Thus, we verify the validity of TMCT on the dynamics of glass-forming liquids not only in the liquid state but also in the supercooled state.
\end{abstract}

\maketitle

\begin{figure*}[!t]
\begin{singlespace}
\centering
\includegraphics[width=12.0cm]{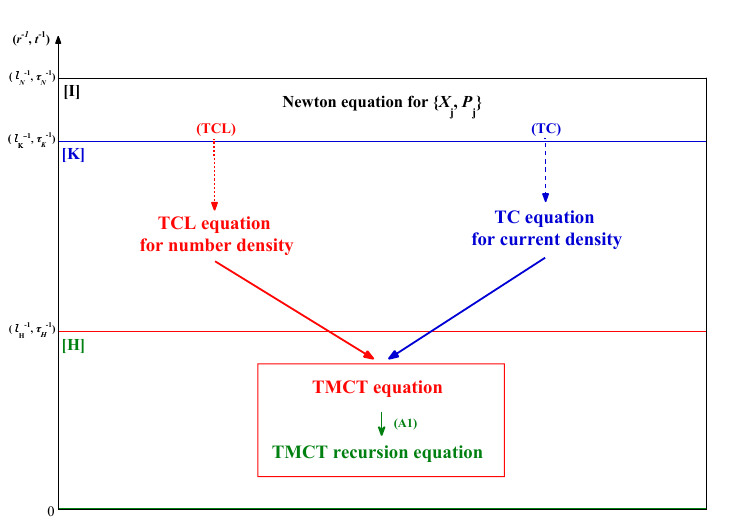}
\caption{(Color online) Classification of the basic equations discussed in the present paper into three stages, [N], [K], and [H], depending on a space ($r$)-time ($t$) scale, where $\ell_i$ and $\tau_i$ indicate the characteristic length and time of interest, respectively. Numbers in the figure indicate equation numbers.}
\label{evo}
\end{singlespace}
\end{figure*}
\section{Introduction}
Over the past few decades, a large number of theoretical attempts have been made to understand the mechanism of the
glass transition in various glass-forming materials \cite{mct84B,mct84L,mct91,ang00,deb01,toku04,bin05,heu08,pa10,ber11}. In 2017, the time-convolutionless mode-coupling theory (TMCT) was proposed to understand the dynamics of glass-forming liquids by the present author \cite{toku17}. Then, the time-convolutionless second-order differential equations for the scaled intermediate scattering functions (TMCT equations) were derived. In 2026, in order to facilitate numerical analysis of those equations, those equations were transformed into the TMCT recursion equations \cite{toku26}. Hence the main purpose of the present paper is to solve those recursion equations numerically and thus to verify the validity of TMCT on the glass transition.

Depending on the space-time scale, there exist three characteristic stages in the system of interest  \cite{toku26}. The first is a microscopic stage [N], where the position $\bm{X}_j(t)$ and momentum $\bm{P}_j(t)$ of the $j$-th particle at time $t$ are governed by the Newton (or Heisenberg) equation.  The second is a kinetic stage [K], where the relevant variables are given by the number densities \(\rho_{\alpha}(\bm{q},t)\) and the current densities $\bm{j}_{\alpha}(\bm{q},t) (\propto d\rho_{\alpha}(\bm{q},t)/dt)$. Here $\alpha=c$ and $\alpha=s$ denote the collective and self cases, respectively, and $\bm{q}$ represents the wavevector where magnitude $q=|\bm{q}|$ is set as $0 \leq q\leq q_K$. The inverse cutoff $q_K^{-1}$ is longer than a linear range $r_0$ of the intermolecular force but shorter than a semi-macroscopic length $\ell_K$, leading to $\ell_K> q_K^{-1}\gg r_0$. The third is a hydrodynamic stage [H], where the relevant variables are given by $\rho_{\alpha}(\bm{q},t)$. Here $q$ is set as $0 \leq q\leq q_c$, where the inverse cutoff $q_c^{-1}$ is shorter than the characteristic length $\ell_H$, leading to $\ell_H> q_c^{-1}>\ell_K$. The cutoff $q_c$ is fixed so that the numerical solutions of the TMCT recursion equations coincide with the simulation results or the experimental data at least on a supercooled state \cite{toku17}. In the following, therefore, we focus on the dynamics of glass-forming liquids in stage [H]. 

As discussed in the previous paper \cite{toku26}, in stage [K] the time-convolution projection-operator method (the so-called TC formulation) proposed by Mori \cite{mori65} is used to derive the linear non-Markovian stochastic equations for $\bm{j}_{\alpha}(\bm{q},t)$ from the Newton equation (see the dashed arrow (TC) in Fig. \ref{evo}), where the memory terms are written as time convolutions involving the correlation functions of the fluctuating forces. Conversely, the time-convolutionless projection-operator method (the so-called TCL formulation) proposed by Tokuyama and Mori \cite{toku75,toku76} is employed for the dynamics of the number densities $\rho_{\alpha}(\bm{q},t)$, as their dynamics begins to dominate the system in stage [H] (see the dotted arrow (TCL) in Fig. \ref{evo}), where the memory terms are time-convolutionless and expressed via the correlation functions of the fluctuating currents. In stage [H], the system is described by the diffusion equation for the scaled intermediate scattering function $f_{\alpha}(q,t)$, which is defined by the density-density correlation function. To obtain closed equations for $f_{\alpha}(q,t)$, the coupled TC equations for $\bm{j}_{\alpha}(\bm{q},t)$ and TCL equations for $\rho_{\alpha}(\bm{q},t)$ are utilized. Thus, one can derive the time-convolutionless mode-coupling theory (TMCT) equations for $f_{\alpha}(q,t)$ previously proposed in Ref. \cite{toku17} (see the down-right arrow and down-left arrow in Fig. \ref{evo}). By employing the Application (A1) discussed in Ref. \cite{toku17}, the TMCT equations are then transformed into the simple recursion equations (see the final arrow with (A1) in Fig. \ref{evo}).

In the present paper, we solve the TMCT recursion equations in stage [H] numerically. As shown later, such equations contain the static structure factor $S(q)$. In general, it is only given numerically by the simulation results or the experimental data. Here we solve those equations in the monodisperse hard sphere system. This is mainly because the wave vector dependence of the static structure factor $S(q)$ is given by the Percus-Yevick model \cite{PY} analytically. Although such a system does not show the glass transition, one can apply the PY model to the polydisperse hard sphere systems from a viewpoint of universality discussed in the previous paper \cite{toku19}. Thus, one can compare the numerical results with the simulation results safely. The molecular-dynamics (MD) simulations have been performed on hard spheres with radius $a_i$ and mass $m_i$ ($i =1, . . . , N$) in a cubic box of volume $V$ at a constant temperature $T$ \cite{toku03,toku031,toku05,toku071}. The distribution of radii is assumed to obey a Gaussian distribution with the standard deviation $\delta$ divided by the average radius $a$, where $m_i$ is proportional to $a^3_i$. Then, the volume fraction $\phi(\delta)$ is given by $\phi(\delta) = \phi(0)(1 + 3\delta^2)$, where $\phi(0) = 4\pi a^3\rho/3$ with $\rho=N/V$. Thus, we compare the numerical results with the simulation results for $\delta =0.0, 0.06$, and 0.15.

\section{Basic equations}
In the present section, we briefly summarize the basic equations obtained by TMCT. We consider the three-dimensional equilibrium glass-forming system, which consists of $N$ particles with mass $m$ and diameter $\sigma$ in the total volume $V$ at temperature $T$.  Let $\xi$ denote the control parameter, such as a volume fraction $\phi(=\pi\rho \sigma^3/6)$ and an inverse temperature $1/T$, where $\rho(=N/V)$ is the number density. 

\subsection{Coupled equations in stage [K]}
We first discuss the equations in stage [K], where $0 \leq q\leq q_K$ with $\ell_K> q_K^{-1}\gg r_0$. The relevant variables are the number density fluctuations $\rho_{\alpha}(\bm{q},t)$ and the current density fluctuations $j_{\alpha}(\bm{q},t)$ given by
\begin{equation}
\begin{split}
\rho_c(\bm{q},t)&=\frac{1}{N^{1/2}}\left[\sum_{j=1}^N\rho_s(\bm{q},t)-N\delta_{\bm{q},0}\right],\\
 \rho_s(\bm{q},t)&=e^{i\bm{q}\cdot\bm{X}_j(t)},
\end{split}
 \label{rhos}
\end{equation}
\begin{equation}
\begin{split}
j_c(\bm{q},t)&=\frac{1}{N^{1/2}}\sum_{j=1}^N \hat{\bm{q}}\cdot\frac{\bm{p}_j(t)}{m} e^{i\bm{q}\cdot\bm{X}_j(t)},\\
j_s(\bm{q},t)&= \hat{\bm{q}}\cdot\frac{\bm{p}_j(t)}{m} e^{i\bm{q}\cdot\bm{X}_j(t)},
\end{split}
\label{currs}
\end{equation}
respectively, where $\langle\rho_s(\bm{q},t)\rangle=\delta_{\bm{q},0}$, and $\langle\rho_c(\bm{q},t)\rangle=\langle j_{\alpha}(\bm{q},t)\rangle=0$. 
Here the brackets denote the average over an equilibrium ensemble. The scaled intermediate scattering function $f_{\alpha}(q,t)$ is then given by
\begin{equation}
f_{\alpha}(q,t)=\langle \rho_{\alpha}(\bm{q},t)\rho_{\alpha}(\bm{q},0)^*\rangle/S_{\alpha}(q) \label{sfa}
\end{equation}
with $S_c(q)=S(q)$ and $S_s(q)=1$, where the static structure factor $S(q)$ is given by $S(q)=\langle |\rho_c(\bm{q},0)|^2\rangle$, $q=|\bm{q}|$, and the asterisk denotes the complex conjugate. 

As discussed in the previous paper \cite{toku17}, by applying the TCL type for $\rho_{\alpha}(\bm{q},t)$, and the TC type for $j_{\alpha}(\bm{q},t)$, one can find the coupled equations for the current-current correlation function $\psi_{\alpha}(\bm{q},t)$ and for the scattering function $f_{\alpha}(\bm{q},t)$ as
\begin{equation}
\begin{split}
\frac{\partial}{\partial t}\psi_{\alpha}(q,t)&=-\gamma_{\alpha}\psi_{\alpha}(q,t)\\
&- \int_0^t\Delta\varphi_{\alpha}(q,t-s)\frac{f_{\alpha}(q,s)}{f_{\alpha}(q,t)}\psi_{\alpha}(q,s)ds,
\end{split}
\label{eqpsi0}
\end{equation}
\begin{equation}
\begin{split}
\frac{\partial}{\partial t}f_{\alpha}(q,t)=-q^2\left[\int_0^t \psi_{\alpha}(q,s)ds \right]f_{\alpha}(q,t)
\end{split}
\label{eqf}
\end{equation}
with the nonlinear memory function
\begin{equation}
\begin{split}
\Delta\varphi_{\alpha}(q,t)&=\frac{v_{th}^2}{2^{n_{\alpha}}\rho}\int_<\frac{d\bm{k}}{(2\pi)^3}v_{\alpha}(\bm{q},\bm{k})^2S(k)S_{\alpha}(|\bm{q}-\bm{k}|)\\
&\times f_c(k,t)f_{\alpha}(|\bm{q}-\bm{k}|,t),
\end{split}
\label{memory}
\end{equation}
where $\gamma_{\alpha}$ is a damping constant to be determined by the fitting with the simulation results or the experimental data and depends only on the intensive parameter, such as the volume fraction $\phi$ \cite{toku17}, and $v_{th}(=(k_BT/m)^{1/2})$ an average thermal velocity. Here $\int_<$ denotes the sum over wave vectors $\bm{k}$ whose magnitudes are smaller than a wavenumber cutoff $q_c$. The vertex amplitude $v_{\alpha}(\bm{q},\bm{k})$ is given by 
\begin{equation}
v_{\alpha}(\bm{q},\bm{k})=\hat{\bm{q}}\cdot\bm{k}c(k)+n_{\alpha}\hat{\bm{q}}\cdot(\bm{q}-\bm{k})c(|\bm{q}-\bm{k}|),\label{vertex}
\end{equation}
where $\rho c(k)=1-1/S(k)$, $\hat{\bm{q}}=\bm{q}/q$, and $n_c=1$ and $n_s=0$. The initial conditions are given by $f_{\alpha}(q,0)=1$ and $\psi_{\alpha}(q,0)=v_{th}^2/S_{\alpha}(q)$. It is worth noting that the equation (\ref{eqf}) for $f_{\alpha}(q,t)$ is time-convolutionless in time, whereas the equation (\ref{eqpsi0}) for $\psi_{\alpha}(q,t)$ involves a time convolution. 

\subsection{TMCT equations in stage [H]}
We next discuss the equations in stage [H], where $0 \leq q\leq q_c$ with $\ell_H> q_c^{-1}>\ell_K$. The relevant variables are given by the density fluctuations $\rho_{\alpha}(\bm{q},t)$. To obtain a single closed equation for $f_{\alpha}(q,t)$ from the coupled equations (\ref{eqpsi0}) and (\ref{eqf}), we first introduce the cumulant function $K_{\alpha}(q,t)$ via
\begin{equation}
f_{\alpha}(q,t)=\exp[-K_{\alpha}(q,t)], \label{fsol}
\end{equation}
which is combined with Eq. (\ref{eqf}) to yield
\begin{equation}
K_{\alpha}(q,t)=q^2\int_0^t D_{\alpha}(q,s)ds=q^2\int_0^t (t-s)\psi_{\alpha}(q,s)ds \label{cumu}
\end{equation}
with the time-dependent diffusion coefficient $D_{\alpha}(q,s)$.

As shown in Ref. \cite{toku17}, integrating Eq. (\ref{eqpsi0}) over $t$ and using the initial condition $\psi_{\alpha}(q, 0) = v_{th}^2/S_{\alpha}(q)$, we obtain the following second-order differential equation for $K_{\alpha}(q, t)$: 
\begin{equation}
\begin{split}
&\frac{\partial^2 K_{\alpha}(q,t)}{\partial t^2} = \frac{q^2v_{th}^2}{S_{\alpha}(q)}-\gamma_{\alpha}\frac{\partial K_{\alpha}(q,t)}{\partial t} \\
&- \int_0^tds \int_0^s d\tau\Delta\varphi_{\alpha}(q,s-\tau)\frac{f_{\alpha}(q,\tau)}{f_{\alpha}(q,s)}\frac{\partial^2 K_{\alpha}(q,\tau)}{\partial \tau^2}, 
\end{split}
\label{Kcumu}
\end{equation}
where the initial conditions are given by $K_{\alpha}(q,0)=0$ and $\partial K_{\alpha}(q,t)/\partial t |_{t=0}=q^2D_{\alpha}(q,t)|_{t=0}=0$. Equation (\ref{Kcumu}) is the TMCT equation for $K_{\alpha}(q,t)$ derived in Ref. \cite{toku17} to describe the dynamics of glass-forming materials in stage [H]. 

If one applies a kind of Markov approximation (A2), defined as $f_{\alpha}(q,\tau)/f_{\alpha}(q,s)\simeq 1$, to Eq. (\ref{Kcumu}), it easily reduces to the ideal TMCT equation discussed in Ref. \cite{toku14}. Here we should note that Eq. (\ref{Kcumu}) does not exhibit any unphysical behavior for intermediate times, whereas the ideal TMCT equation shows negative values of the non-Gaussian parameter for intermediate times \cite{toku17}.

\subsection{TMCT recursion equations in stage [H]}
By using the approximation (A1), defined as $|\psi_{\alpha}(q,t)D_{\alpha}(q,t)|\ll 1$ in Ref. \cite{toku17}, we next derive a simpler equation than Eq. (\ref{Kcumu}). We first integrate Eq. (\ref{Kcumu}) over $t$ and then evaluate the memory term by performing integration by parts and employing the approximation (A1). After tedious calculations, one finally obtains
\begin{equation}
\begin{split}
&K_{\alpha}(q,t) = \frac{q^2v_{th}^2}{S_{\alpha}(q)}C_{\alpha}(t) \\
&- \int_0^{t}ds e^{-\gamma_{\alpha}(t-s)}\int_0^{s}d\tau\Delta\varphi_{\alpha}(q,s-\tau)\frac{f_{\alpha}(q,\tau)}{f_{\alpha}(q,s)}K_{\alpha}(q,\tau),
\end{split}
\label{K0f}
\end{equation}
where
\begin{equation}
C_{\alpha}(t)=(\gamma_{\alpha} t-1+e^{-\gamma_{\alpha} t})/\gamma_{\alpha}^2.\label{Ca}
\end{equation}
Equation (\ref{K0f}) is the TMCT recursion equation used to discuss the dynamics of glass-forming materials in stage [H]. Here, we should emphasize that it does not cause any unphysical behavior for intermediate times because the approximation (A2) is not employed in its derivation. In fact, the non-Markovian term given by $f_{\alpha}(q,\tau)/f_{\alpha}(q,s)$ in Eq. (\ref{K0f}) ensures the accurate behavior of physical quantities for intermediate times \cite{toku17}.

From Eq. (\ref{K0f}), one can determine the asymptotic forms of $K_{\alpha}(q,t)$. For short times $t \ll 1/\gamma_{\alpha}$, we obtain the following expression for an arbitrary value of $\xi$:
\begin{equation}
K_{\alpha}(q,t)\simeq \frac{q^2v_{th}^2}{2S_{\alpha}(q)}t^2. \label{K0}
\end{equation}
In the long-time limit $t \rightarrow \infty$, we obtain for $\xi < \xi_c$:
\begin{equation}
K_{\alpha}(q,t) \simeq q^2D_{\alpha}(q)t \label{Kin}
\end{equation}
with the $q$-dependent long-time diffusion coefficient
\begin{equation}
D_{\alpha}(q) = D_{\alpha}(q,t=\infty) = \frac{v_{th}^2/S_{\alpha}(q)}{\gamma_{\alpha}+M_{\alpha}(q)}, \label{Dal}
\end{equation}
where the long-time memory integral $M_{\alpha}(q)$ is given by $M_{\alpha}(q)=\int_0^{\infty}\Delta\varphi_{\alpha}(q,s)ds$, and $\xi_c$ is the critical value of $\xi$ discussed later. The long-time diffusion coefficient $D_{\alpha}(q)$ thus depends on the damping constant $\gamma_{\alpha}$ and $M_{\alpha}(q)$.

\begin{figure}
\begin{center}
\includegraphics[width=9.5cm]{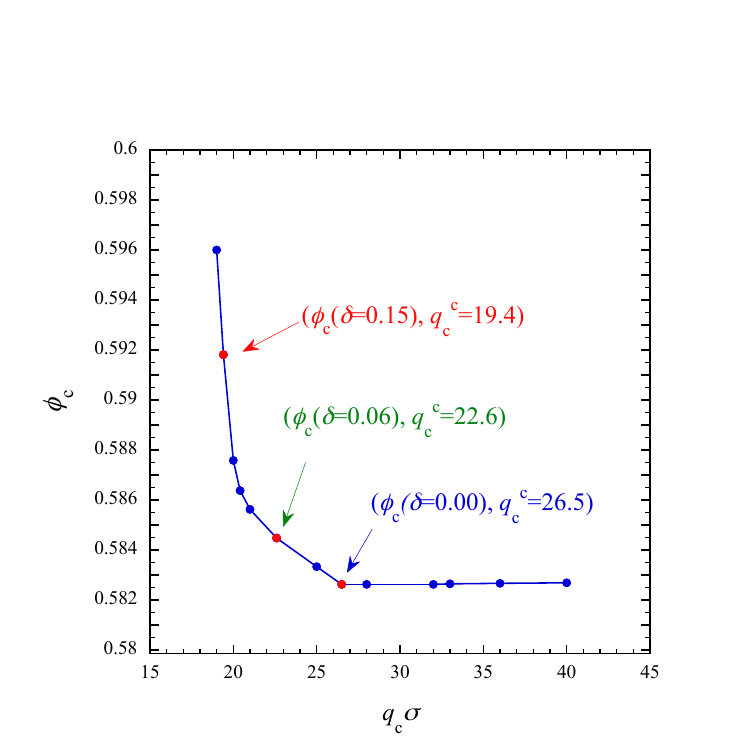}
\end{center}
\caption{(Color online) A plot of the critical volume fraction $\phi_c$ versus wave number cutoff $q_c$. The symbols $(\bullet)$ indicate $\phi_c$ calculated for different $q_c$. Arrows indicate the critical volume fractions $\phi_c(\delta)$ at different values of $\delta$. The solid line indicates the guide to eye.}
\label{phic}
\end{figure}
\begin{table}[b]
\caption{$\phi_c$, $\phi_s$, $\phi_l$, and $q_c^c$ for different values of $\delta$, where the values of $\phi_i (i=l, s, g)$ are taken from Ref. \cite{toku19}, and the asterisk (*) indicates the expected value estimated from $\phi_g(\delta=0.15)$.}
\begin{center}
\begin{tabular}{cccccc}
\hline
$\delta$ & $\phi_l$  & $\phi_s$ & $\phi_g$ & $\phi_c$& $q_c^c$ \\
\hline
0.00 & 0.4000 & -- & -- &0.5826 & 26.5  \\
0.06 &  0.4017 &0.5338 & 0.5824* &0.5845  &22.6 \\
0.15 &  0.4068  &0.5405 & 0.5898 &0.5919  &19.4 \\
\hline
\end{tabular}
\end{center}
\label{table-1}
\end{table}
\subsection{An ergodic to non-ergodic transition}
As shown in previous papers \cite{toku17,toku26}, Eqs. (\ref{Kcumu}) and (\ref{K0f}) ensure the existence of an ergodic to non-ergodic transition at the critical point $\xi_c$, above which the scaled scattering function $f_{\alpha}(q,t)$ reduces to a non-zero value $f_{\alpha}(q)$ for long times (so-called the non-ergodicity parameter \cite{mct84B,mct84L,mct91}). When $\xi\geq \xi_c$, introducing the non-ergodicity cumulant $K_{\alpha}(q)$ by 
\begin{equation}
f_{\alpha}(q)=\exp[-K_{\alpha}(q)], \label{cumu_ne}
\end {equation}
one can obtain a closed equation for $K_{\alpha}$ from Eq. (\ref{K0f}) 
\begin{equation}
K_{\alpha}(q)=\lim_{t\rightarrow \infty}K_{\alpha}(q,t)=\frac{1}{\mathpzc{F}_{\alpha}(q)}, \label{ene}
\end{equation}
which leads to 
\begin{equation}
f_{\alpha}(q)=\lim_{t\rightarrow \infty}f_{\alpha}(q,t)=\exp\left[- \frac{1}{\mathpzc{F}_{\alpha}(q)}\right]\label{fq}
\end{equation}
with the long-time limit of the nonlinear memory function
\begin{equation}
\begin{split}
&\mathpzc{F}_{\alpha}(q,f_c,f_{\alpha}) = \lim_{z\rightarrow 0}\frac{z\Delta\varphi_{\alpha}[q,z]}{q^2v_{th}^2}S_{\alpha}(q) \\
&= \frac{1}{2^{n_{\alpha}}(2\pi)^3}\int_< d\bm{k}V_{\alpha}^{(2)}(q, k, |\bm{q}-\bm{k}|) f_c(k)f_{\alpha}(|\bm{q}-\bm{k}|),
\end{split}
\label{Ga1}
\end{equation}
where the vertex $V_{\alpha}^{(2)}$ is given by
\begin{equation}
V_{\alpha}^{(2)}(q, k, |\bm{q}-\bm{k}|)=S_{\alpha}(q)S_c(k)S_{\alpha}(|\bm{q}-\bm{k}|)v_{\alpha}(\bm{q},\bm{k})^2/(\rho q^2).\label{V}
\end{equation}
 Here $\Delta\varphi_{\alpha}[q,z]$ indicates the Laplace transform of the memory function $\Delta\varphi_{\alpha}(q,t)$. The critical point $\xi_c$ is thus determined by solving Eq. (\ref{ene}) numerically. In fact, $K_{\alpha}(q)$ is considered to be a type of the Lambert W-function. Hence this mathematically ensures that there exists a critical point. Then, it is shown that at the critical point there exists a maximum critical wavenumber cutoff $q_c^c$. We also note here from Eq. (\ref{Dal}) that at $\xi_c$ the diffusion coefficient $D_{\alpha}(q)$ becomes 0 as $D_{\alpha}(q)\sim \lim_{t\rightarrow \infty}(t\mathpzc{F}_{\alpha}(q))^{-1}=0$.

\section{Numerical results on hard sphere systems}
The main purpose of the present paper is to show how to perform numerical calculations of the TMCT recursion equations (\ref{K0f}) consistently, so that the obtained results match the given simulation results such as the long-time self-diffusion coefficient $D_s(\phi)$. We first mention that Eq. (\ref{K0f}) contains two unknown parameters, the damping constant $\gamma_{\alpha}$ and the cutoff $q_c$, whereas Eq. (\ref{ene}) contains only $q_c$. Both parameters must be fixed by using the simulation results \cite{toku17}. In order to find them, however, one must solve the recursion equations together with the simulation results self-consistently. Since it is a tedious procedure, we simply set $\gamma_{\alpha}=0$ here. This is mainly because $\gamma_{\alpha}$ is negligible compared to the long-time memory integral $M_{\alpha}(q)$ in Eq. (\ref{Dal}) near the critical point $\phi_c$. However, we also use it here to obtain $q_c$ even in a liquid state for reference, although $\gamma_{\alpha}\neq0$ might affect the values of $q_c$ away from $\phi_c$. Hence the unknown parameter is only the cutoff $q_c$. Here we set the time step $\Delta t$ and the wavenumber step $\Delta k$ simply as $\Delta t=0.06$ and $\Delta k=0.05$. Here we note that a choice of smaller values for $\Delta t$ and $\Delta k$ may affect the value of $q_c$ slightly.
\begin{figure}
\begin{center}
\includegraphics[width=9.5cm]{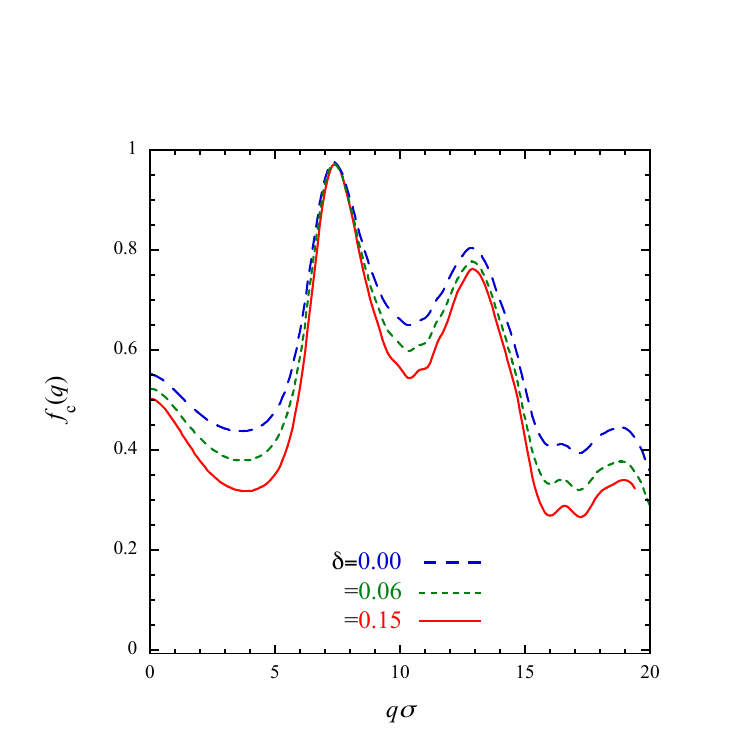}
\end{center}
\caption{(Color online) A plot of the non-ergodicity parameter $f_c(q)$ versus wavenumber $q$ at $\phi_c(\delta)$. The long dashed line, the dashed line, and the solid line indicate $f_c(q)$ at $\delta=0.0$, 0.06, and 0.15, respectively.}
\label{fcq}
\end{figure}
\begin{figure}
\begin{center}
\includegraphics[width=9.5cm]{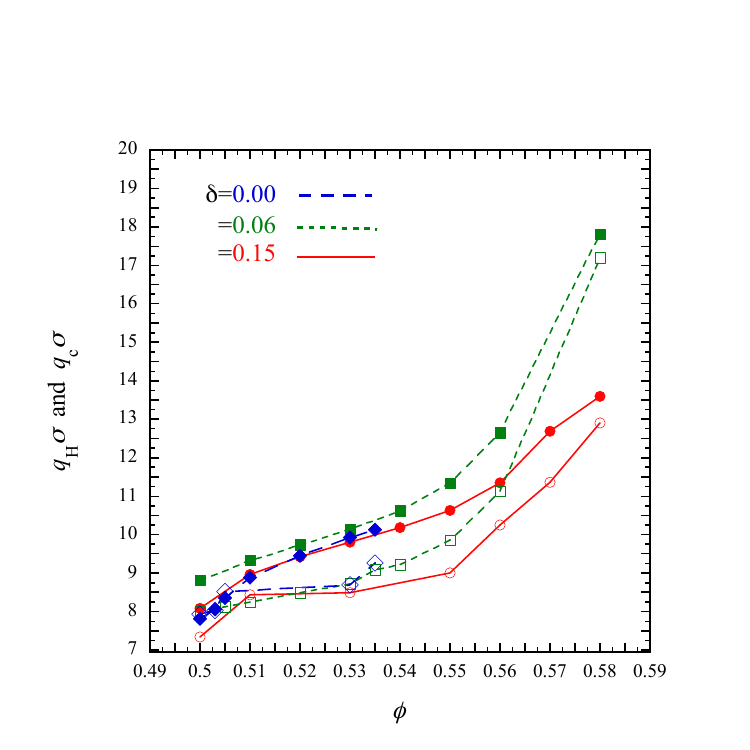}
\end{center}
\caption{(Color online) A plot of the wavenumber cutoff $q_c\sigma$ versus volume fraction $\phi(\delta)$. The bold symbols $(\Diamond)$, $(\Box)$, and $(\circ)$ indicate the obtained results for $q_c$ at $\delta=$0.0, 0.06, and 0.15, respectively, while the open symbols indicate the characteristic wavenumber $q_H$. The lines are a guide to eye. }
\label{ell}
\end{figure}
In order to solve Eq. (\ref{K0f}) numerically, we take the monodisperse hard spheres as a simple example, where the control parameter $\xi$ is given by the volume fraction $\phi$. This is mainly because the static structure factor $S(q)$ is given by PY model analytically. As discussed in the previous paper \cite{toku19}, one can apply the PY model to the polydisperse hard spheres from a viewpoint of universality, where the volume fraction $\phi$ is replaced by $\phi(\delta)(= \phi(0)(1 + 3\delta^2))$. From the molecular-dynamics (MD) simulations \cite{toku03,toku031,toku05,toku071}, the liquid point $\phi_{\ell}$ above which a liquid state [L] appears from a gas state, the supercooled point $\phi_s$ above which the supercooled state [S] appears from a liquid state [L], the glass transition point $\phi_g$ above which a glass state [G] appears from a supercooled state [S] are listed in Table \ref{table-1} for three different values $\delta$ = 0.00, 0.06, and 0.15 \cite{toku19}. Then, the long-time self-diffusion coefficient $D_s(\phi(\delta))$ obtained by the MD simulations is also shown to obey the following power law within statistical error \cite{toku19}:
\begin{equation}
\frac{D_s(\phi(\delta))}{\sigma v_{th}}=\bigg(1-\frac{\phi(\delta)}{\phi_c(\delta)}\bigg)^2. \label{ltsd}
\end{equation}
From a viewpoint of universality, the following relation holds \cite{toku19}:
\begin{equation}
\frac{\phi(\delta)}{\phi_c(\delta)}=\frac{\phi(\delta')}{\phi_c(\delta')}, \label{ur}
\end{equation}
where the critical volume fraction $\phi_c(\delta)$ is listed in Table \ref{table-1} at $\delta=$0.00, 0.06, and 0.15.
\begin{table}[b]
\caption{The wavenumber cutoff $q_c$ and the characteristic cutoff $q_H$ for typical values of $\phi$ at $\delta$=0.06 and 0.15 }
\begin{center}
\begin{tabular}{ccccccc}
\hline
 $\delta$& $0.06$&  &  & $0.15$&  \\
\hline
$\phi$ & $q_H$  & $q_c$ &  & $q_H$& $q_c$& \\
\hline
0.50 & 8.00 & 8.81 & &7.34 & 8.08& \\
0.55 &  9.85 & 11.34& & 9.01&10.63&\\
0.56 &  11.14  &12.65 &  & 10.26 &11.35 &\\
0.58 &  17.20  &17.80 &  &12.90 &13.60 &\\
\hline
\end{tabular}
\end{center}
\label{table-2}
\end{table}

\begin{figure}
\begin{center}
\includegraphics[width=9.5cm]{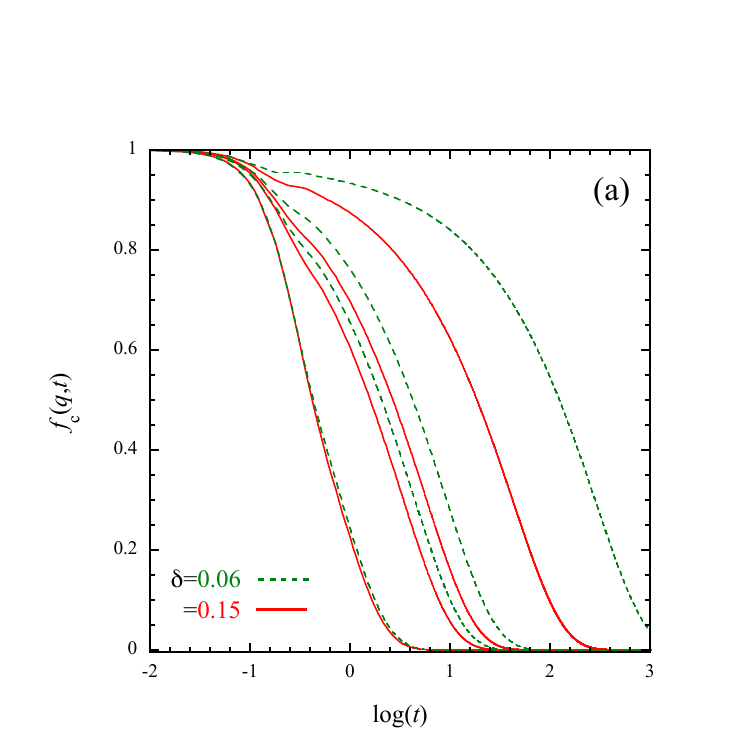}
\includegraphics[width=9.5cm]{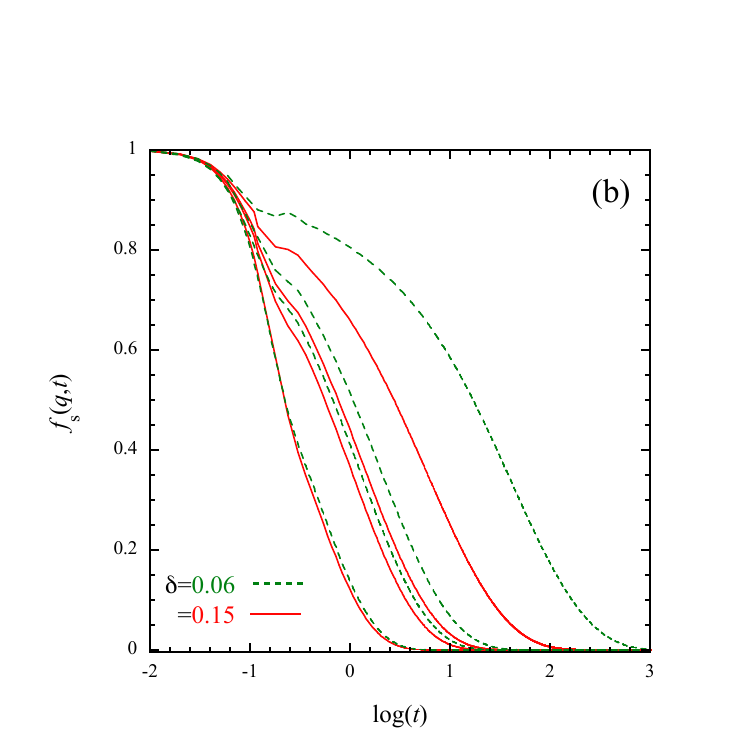}
\end{center}
\caption{(Color online) A plot of the intermediate scattering function $f_{\alpha}(q,t)$ versus time $t$, where (a) $f_c(q,t)$ and (b) $f_s(q,t)$. The solid lines indicate the numerical results at $\delta =0.15$ and the dashed lines at $\delta=0.06$ for $\phi=$0.50, 0.55, 0.56, and 0.58 from left to right, respectively.}
\label{fqct}
\end{figure}
\subsection{Cutoff dependence of critical volume fraction $\phi_c(q_c)$}
By solving Eq. (\ref{ene}), we first find the critical cutoff $q_c^c$ at a different critical point $\phi_c(\delta)$ listed in Table \ref{table-1}. In order to calculate the integral over the wavevector $\bm{k}$ in Eq. (\ref{Ga1}), we set the wavenumber step $\Delta k$ as $\Delta k=0.05$ for simplicity. At a given value of $q_c$ one can solve Eq. (\ref{K0f}) numerically and then find the cutoff dependence of $\phi_c(q_c)$ and also the non-ergodicity parameter $f_c(q)$. The numerical results for $q_c^c(\delta)$ are then listed in Table \ref{table-1}. In Fig. \ref{phic} the cutoff dependence of $\phi_c(q_c)$ is plotted. As $q_c$ increases, $\phi_c(q_c)$ decreases until it reaches the value of $\phi_c=0.5826$ at $q_c\sigma=26.5$. Then, $\phi_c$ remains constant at 0.5826 for $26.5\leq q_c\sigma\leq 32.0$. For $q_c\sigma> 32.0$, $\phi_c$ starts to increase slightly. Hence we conclude that the critical wavenumber cutoff $q_c^c\sigma$ for $\delta=0.00$ should be 26.5. This is mainly because for $q_c\sigma>26.5$ the inverse length cutoff $q_c^{-1}$ becomes smaller than $q_c^{c-1}$. Such a length cutoff is unphysical to describe the macroscopic system. In Fig. \ref{fcq} the non-ergodicity parameter $f_c(q)$ is also plotted at each value of $\phi_c(\delta)$.

\begin{table}[b]
\caption{The long-time self diffusion coefficient $D_s$ for typical values of $\phi$ at $\delta$=0.06 and 0.15. The asterisk (*) indicates the expected value estimated from that calculated at $t=12000$.}
\begin{center}
\begin{tabular}{ccccc}
\hline
$\delta=0.06$& &$\log(D_s)$&  &     \\
\hline
$\phi$ & simulation  & calculation &  & Equation (\ref{ltsd}) \\
\hline
0.50 & -1.6367 & -1.6808 & &-1.6799 \\
0.55 & -2.4587  & -2.4561& & -2.4579\\
0.56 &  -2.7707  &-2.7565 &  & -2.7552 \\
0.58 &  -4.3625  &-4.2305* &  &-4.2271 \\
\hline
\end{tabular}
\end{center}
\begin{center}
\begin{tabular}{ccccccc}
\hline
$\delta=0.15$& &$\log(D_s)$&  &     \\
\hline
$\phi$ & simulation  & calculation &  & Equation (\ref{ltsd}) \\
\hline
0.50 & -1.6279& -1.6377 & &-1.6379 \\
0.55 &  -2.2772 & -2.3175& & -2.3201\\
0.56 &  -2.5466  &-2.5576 &  & -2.5569\\
0.58 &  -3.4398  &-3.4209&  &-3.4134\\
\hline
\end{tabular}
\end{center}
\label{table-3}
\end{table}
\subsection{Numerical calculation of Eq. (\ref{K0f})}
We now solve the TMCT recursion equation (\ref{K0f}) numerically at a given value of $\phi$. In principle, the calculation must be done so that the long-time self-diffusion coefficient $D_s$ coincides with that obtained by the simulation. However, due to the variance in the simulation results, we compare the calculated values of  $D_{s}$ with Eq. (\ref{ltsd}) within the margin of error. As discussed in Ref. \cite{toku19}, the characteristic length $\ell_H$ has been estimated in the hard sphere systems by analyzing the simulation results through the mean-field theory \cite{toku06,toku07}. In Fig. \ref{ell}, the wavenumber $q_H(=\ell_H^{-1})$ is plotted versus $\phi$. As $\phi$ increases, $q_H$ is shown to increase. Here we note that since in the monodisperse hard sphere the crystallization occurs for $\phi>0.535$ \cite{toku19,toku07}, any data for such higher volume fractions are meaningless and the critical volume fraction $\phi_c(0)$ obtained here is just an artificial one.
\begin{figure}
\begin{center}
\includegraphics[width=9.5cm]{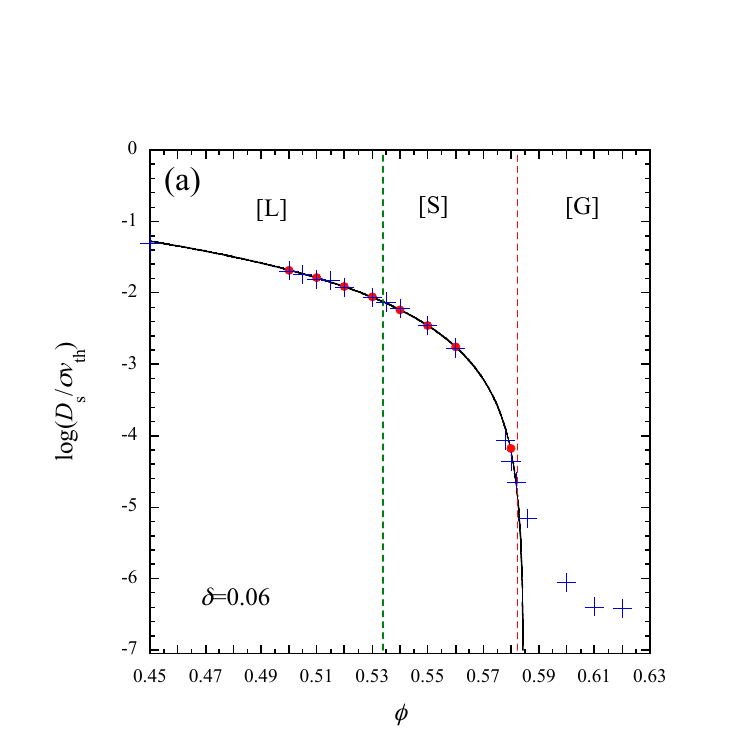}
\includegraphics[width=9.5cm]{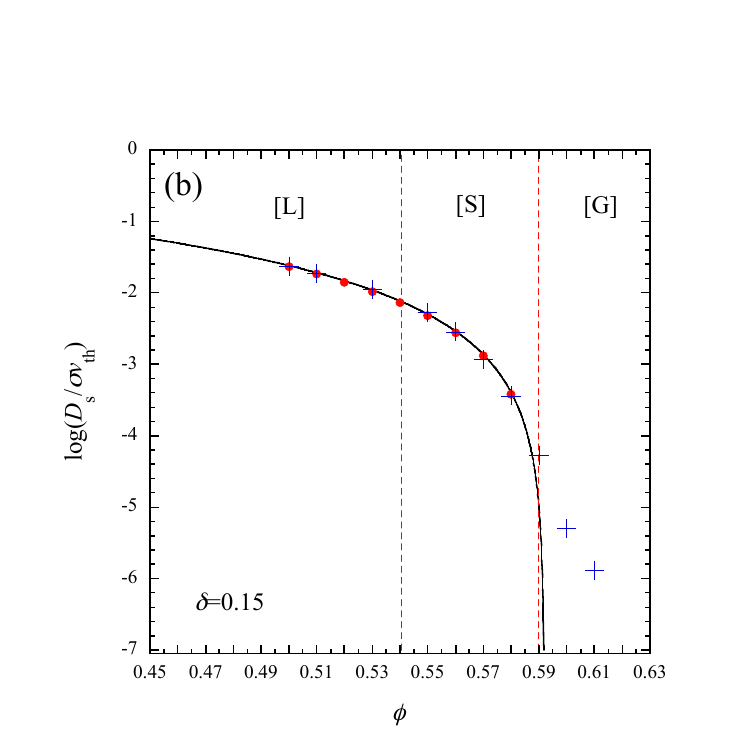}
\end{center}
\caption{(Color online) A log plot of the self-diffusion coefficient $D_s/\sigma v_{th}$ versus volume fraction $\phi$ at (a) $\delta=0.06$ and (b) 0.15. The symbols $(\bullet)$ indicate the calculated results and the symbols $(+)$ the simulation results \cite{toku03,toku031,toku05,toku071}. The solid line indicates the power law given by Eq. (\ref{ltsd}). The vertical dashed lines indicate  $\phi_s$, and $\phi_g$ from left to right, respectively.}
\label{DSL06}
\end{figure}
In Figs. \ref{fqct}(a) and \ref{fqct}(b), the collective intermediate-scattering function $f_c(q_m,t)$ and the self-intermediate function $f_s(q_m,t)$ are plotted for different volume fractions at $\delta =0.06$ and 0.15, respectively, where $q_m$ indicates the wavenumber at a peak position of $S(q)$. The wavenumber cutoff $q_c$ is thus found at each value of $\phi$ (see Table \ref{table-2}). The cutoff $q_c$ is shown to satisfy the relation $q_c^c>q_c>q_H$. In Fig. \ref{ell}, the cutoff $q_c$ is plotted for different volume fractions. As $\phi$ increases up to $\phi_c$, $q_c$ increases up to $q_c^c$, keeping the relation $q_c>q_H$. Here we mention that the values of $q_c$ depend on the magnitudes of the steps $\Delta t$ and $\Delta k$ sensitively but the relation $q_c>q_H$ is not changed. Finally, we should note that since $\Delta t$ is set as 0.06, the dynamics of $f_{\alpha}(q_m,t)$ for short times $0.01\leq t \leq 0.06$ are just adjusted by using Eq. (\ref{K0}) for a guide to eye in Figs. \ref{fqct}.

In Figs. \ref{DSL06}(a) and \ref{DSL06}(b), the long-time self-diffusion coefficients $D_s(\phi)$ obtained by the molecular-dynamics simulations at $\delta =0.06$ and 0.15 \cite{toku03,toku031,toku05,toku071} are plotted versus $\phi$, respectively. The wavenumber cutoff $q_c$ is appropriately chosen so that the calculated diffusion coefficient coincides with the power law given by Eq. (\ref{ltsd}) within statistical error (see Table \ref{table-3}). In both figures the simulation results are shown to be well described by the power law given by Eq. (\ref{ltsd}) both in [L] and [S]. For $\phi>\phi_g$, however, they start to deviate from the power law in [G]. Therefore, the numerical results of the cutoff $q_c$ are obtained only in [L] and [S]. Here, we note that the calculated value of $D_{s}$ at $\phi = 0.58$ ($\delta = 0.06$) is an estimated value extrapolated from the calculation up to $t = 12000$. This limitation is primarily due to the limited memory capacity (8 GB) of the personal computer used to store the long time-history data. In fact, using a time step of $\Delta t = 0.06$ took more than 52 hours to reach $t = 12000$ at $\phi = 0.58$ ($\delta = 0.06$).

\section{Summary}
In the present paper, we have clarified how the TMCT recursion equation (\ref{K0f}) can describe the dynamics of polydisperse hard spheres in both states [L] and [S] well. This would be also true even in other glass-forming liquids. The TMCT equation contains two unknown parameters, the damping constant $\gamma_{\alpha}$ and the wavenumber cutoff $q_c$. Here we have set $\gamma_{\alpha}$ to be 0 for simplicity. Then, we have shown how to solve the recursion equation self-consistently together with the comparison of the numerical solutions with the simulation results. However, due to the variance in the simulation results, we have compared the calculated values of  $D_{s}$ with Eq. (\ref{ltsd}) within the margin of error. 
Thus, we have fixed the value of $q_c$ safely (see Table \ref{table-2}). This scenario would work even when $\gamma_{\alpha}\neq0$. Then, not only $D_s$ but also the short-time dynamics must be compared with those of the simulation results consistently. Hence the cutoff $q_c$ is expected to be slightly modified as compared to those obtained here. 

As discussed in Ref. \cite{toku18}, the present approach is directly applicable to the polydisperse colloidal suspensions since $S(q)$ is also given by the Percus-Yevick model \cite{PY} analytically. In general, it is also applicable to any glass-forming liquids if $S(q)$ is available by the simulations or the experiments. In fact, in Ref. \cite{toku191} the TMCT equations have been extended to describe the glass-forming ionic liquids, although $S(q)$ is not known yet.

Finally, we should make a comment on the magnitudes of steps $\Delta k$ and $\Delta t$. In this paper, we simply set them to $\Delta k = 0.05$ and $\Delta t = 0.06$, mainly due to the limited memory capacity required to store the time-history data. For example, with $\Delta t = 0.06$, the computation at $\phi = 0.58$ took over 52 hours; consequently, using a smaller step such as $\Delta t = 0.001$ would require more than 3,120 hours, making it impractical. Even if one sets the values of $\Delta k$ and $\Delta t$ smaller than those chosen here, however, the values of cutoff $q_c$ would change only slightly as compared to those obtained here. Thus, the whole scenario discussed in this paper holds qualitatively well.

Calculations at volume fractions $\phi$ even closer to the critical point $\phi _{c}$, which require significantly larger memory capacities and longer computation times, are left for future studies by younger researchers interested in this field.

Acknowledgements

The author wishes to thank the personal computer (equipped with 8 GB of memory) that faithfully carried out the lengthy numerical computations in this first numerical study of my career. The author is also grateful to the scientific community for inspiring discussions and continued interest in the time-convolutionless mode-coupling theory.

\end{document}